\documentclass[pdflatex,sn-mathphys-num]{sn-jnl}
\usepackage[utf8]{inputenc}

\usepackage{geometry}
\usepackage{graphicx}%
\usepackage{multirow}%
\usepackage{amsmath,amssymb,amsfonts}%
\usepackage{amsthm}%
\usepackage{mathrsfs}%
\usepackage[title]{appendix}%
\usepackage{xcolor}%
\usepackage{textcomp}%
\usepackage{manyfoot}%
\usepackage{booktabs}%
\usepackage{algorithm}%
\usepackage{algorithmicx}%
\usepackage{algpseudocode}%
\usepackage{listings}%

\theoremstyle{thmstyleone}%
\theoremstyle{thmstyletwo}%

\theoremstyle{thmstylethree}%

\graphicspath{{Figures/}}
\usepackage[inkscapelatex=false]{svg}

\begin{document}

\title[Article Title]{Accelerated Yeast Hybridization Platform}


\author*[1]{\fnm{Matthias} \sur{Le Bec}}\email{matthias.lebec@gmail.com}

\author[2]{\fnm{Eleonora} \sur{Secchi}}\email{secchi@ifu.baug.ethz.ch}

\author[1]{\fnm{Lucio} \sur{Isa}}\email{lucio.isa@mat.ethz.ch}

\affil[1]{\orgdiv{Materials Department}, \orgname{ETH Zürich}, \orgaddress{\street{Vladimir-Prelog-Weg 1-5/10}, \city{Zürich}, \postcode{8093}, \country{Switzerland}}}

\affil[2]{\orgdiv{Civil, environmental and Geomatic Engineering Department}, \orgname{ETH Zürich}, \orgaddress{\street{Laura-Hezner-Weg 7}, \city{Zürich}, \postcode{8093}, \country{Switzerland}}}


\abstract{Classical yeast breeding enables non-GMO strain improvement by harnessing yeast sexual reproduction. However, homothallic strains—which are prevalent among wild and industrial \textit{Saccharomyces cerevisiae} lineages—can switch their mating type and self-fertilise, which prevents the use of mass-mating protocols and requires manual micromanipulation of individual spores, drastically restricting the breeding throughput. Here, we present a high-throughput hybridization platform using sequential capillarity-assisted particle assembly (sCAPA) to generate over a thousand spore pairs per square millimetre. Microscopy time-lapse imaging confirms that spore physical proximity promotes direct cross-mating immediately upon germination, reaching a 96~\% hybridization success rate among viable, compatible spore pairs. We isolate the non-GMO hybrids and simplify downstream automated screening by developing a spore-surface fluorescent staining method and achieve single-pair sorting via fluorescence-activated cell sorting (FACS) into 96-well plates. PCR analysis confirms the generation of outbred hybrids from a homothallic parental line. This physical micro-patterning strategy reduces a major labour bottleneck of yeast breeding and offers a scalable route for industrial strain development.}




\maketitle

\section{Introduction}\label{sec1}
Yeasts are unicellular fungi that are essential to numerous large-scale industries, from fermented food and beverages to biofuel production. Each of these applications relies on specific processes, fermentation conditions and targets different outputs. Yeast strains, mainly from the \textit{Saccharomyces} genus, have been selected over centuries to improve their performance, adapting their metabolic activities for the different nutrient profiles and desired secondary metabolites. These breeding efforts are continuing today, exploring the potential of new wild isolates and non-conventional yeasts.
Yeast phenotypic traits can be engineered in various ways. The most powerful and versatile tools rely on targeted genetic modification such as CRISPR/Cas9, but produce strains classified as Genetically Modified Organisms (GMOs) which face strict regulatory restrictions. To develop non-GMO strains, three strategies are employed: random mutagenesis, standard Adaptive Laboratory Evolution (ALE) and classical breeding. Random mutagenesis uses physical or chemical agents (such as UV radiation or ethyl methanesulfonate) to rapidly generate genetic variation and is followed by phenotypic screening. ALE relies on asexual cell division (mitosis) under sustained or iterative selective pressure to accumulate beneficial mutations, optionally coupled with random mutagenesis to accelerate diversification. Although small incremental genetic changes can effectively optimise certain traits, both mutation-based strategies are often inefficient at driving large, multi-locus metabolic rearrangements~\cite{dragosits_adaptive_2013}.

In contrast, sexual reproduction---wherein two reproductive cells (gametes) fuse to generate hybrid offspring---offers two key advantages: it induces large genetic recombination and mixes distinct parental genomes~\cite{steensels_interspecific_2021}. Specifically, genetic diversification starts during meiosis with the production of haploid spores, where homologous recombination events (e.g. crossing over) induce random genetic exchanges between non-sister chromatids, generating novel allele combinations and structural variations such as gene duplications. Subsequently, homologous chromosome pairs separate with independent assortment during the change from diploidy to haploidy. This leads to the shuffling of the chromosomes in different combinations, yielding four genetically unique haploid spores from one diploid cell. Upon germination, mating-type compatible haploid pairs in close physical proximity undergo cell fusion and nuclear integration (karyogamy), combining two distinct haploid genomes from either the same (inbred) or different (outbred) parental lineages. This merges two distinct sets of genes and alleles into a single heterozygous diploid, which can combine complementary gene repertoires, mask deleterious recessive alleles, and create synergistic beneficial interactions (heterosis)~\cite{shapira_extensive_2014}. Through such large genetic changes, sexual reproduction allows strains to escape suboptimal stable states (or local minima) in complex metabolic networks, for which the small incremental steps of mitotic evolution would be insufficient~\cite{steensels_interspecific_2021, marullo_breeding_2006}.

Classical breeding techniques for yeast leverage these natural reproductive mechanisms, mainly using two different approaches~\cite{krogerus_novel_2017}: mass-mating and spore-to-spore mating. Mass-mating consists of pooling large numbers of spores (or haploid cells) to maximise random hybridization. However, many wild and industrial yeast species across diverse genera---e.g. \textit{Saccharomyces}, \textit{Schizosaccharomyces}, \textit{Komagataella} or \textit{Kluyveromyces}---can self-fertilise (homothallism) thanks to their capacity to switch their mating type through species-specific gene conversion or chromosomal inversion mechanisms~\cite{butler_evolution_2004, barsoum_3_2010, haber_mating-type_2012, klar_unique_2014, hanson_mating-type_2014, hanson_flipflop_2017, hanson_evolutionary_2017}. Consequently, an isolated spore rapidly self-fertilises (auto-diploidizes) with its own progeny before it can encounter and outcross with a foreign spore, making mass-mating protocols highly inefficient.
To cross-hybridize yeast strains with mating-type-switching capacities, a spore-to-spore mating approach is preferred to favour direct mating after germination. This method consists of positioning two single spores adjacent to one another on an agar surface and monitoring their mating. However precise, the workflow faces the severe bottleneck of the manual micromanipulation of single spores using specialised dissection microscopes~\cite{morin_dissection_2009}. Spore manipulation is typically limited to $\sim$10-50 pairs/hour, depending on the user experience~\cite{ludlow_high-throughput_2013}. In addition to these labour-intensive and low-throughput methods, the poor sporulation and low mating efficiencies typical of industrial strains render classical breeding impractical at scale. While microfluidic hydrodynamic trap arrays have been developed to immobilise individual vegetative yeast cells~\cite{crane_microfluidic_2014} or to pair and fuse mammalian cells~\cite{skelley_microfluidic_2009, dura_deformability-based_2014}, such flow-through devices rely on closed channels that are prone to clogging and poorly suited for downstream retrieval.

In this work, we present an Accelerated Yeast Hybridization Platform, which goes beyond the state-of-the-art by harnessing the capabilities of micro-patterning via capillary assembly~\cite{ni_capillary_2018, boggon_single-cell_2023, le_bec_shaping_2026}. 
Capillarity-assisted particle assembly (CAPA) allows the deposition of single microscale objects, here yeast spores, within micro-fabricated cavities, or  traps, by exploiting the capillary forces generated by a receding meniscus moving over a trap array. The deposition process is automated and can be repeated by manually exchanging the objects to be deposited, resulting in the sequential filling of the traps~\cite{ni_programmable_2016}. This sequential CAPA deposition strategy (sCAPA) thus allows one to obtain a large number of pairs composed of two different spores patterned on a surface organised in regular arrays within an hour and with minimal hands-on time. The ease of assembling thousands of spore pairs in direct physical contact substantially increases the throughput of targeted cross-mating, bypassing sexual breeding bottlenecks while maintaining a strict non-GMO status.

\section{Results}\label{sec2}

\subsection{Yeast spore patterning}\label{subsec2.1}

To achieve a high assembly yield with sCAPA, the deposited objects must have a narrow size distribution, be stable against aggregation and have low adhesion to the substrate. While these characteristics are typically achieved with synthetic colloids, \textit{S. cerevisiae} spores are known to adhere strongly to each other by hydrophobic interactions \cite{ballou_developmental_1977,rockmill_9_1991}, leading to relatively stable aggregates that would prevent the precise patterning of single spores. To successfully perform CAPA with yeast spores, we therefore dispersed them in a high-pH buffer containing biocompatible surfactants to reduce spore adhesion and improve suspension stability (see Figure S1). Residual aggregates were further dispersed by a tip-sonication step just before each deposition.
Starting from stable dispersions of non-aggregated spores, we then performed a two-step CAPA workflow ($\sim$30~min per deposition, $\sim$1~h total) to produce controlled arrays of spore pairs. 
The first step (CAPA~\#1) aims at depositing single spores of Strain~\#1 into individual traps (green spores, Figure 1A; see also Supplementary Movie 1).  A second step (CAPA~\#2) fills the remaining trap space with spores of Strain~\#2 (red spores, Figure 1A). 
Although this workflow is highly successful, some traps can fail to catch any spore, or two spores of the same type can be occasionally simultaneously trapped, thus blocking access for the other type (Figure 1B).
Because of the variability of each deposition step, the obtained 2D trap arrays are composed of a mixture of correct spore pairs (one green and one red spore, highlighted with yellow ellipses in Figure 1B and Figure S2), single spores (either green or red), monocolour pairs (either green or red), or empty traps (Figure 1C).

By optimizing trap size and deposition conditions (see Methods), we achieved a sCAPA yield of 30.4$\pm1.6$~\% ($n=3$ biological replicates) for the correct deposition of one green and one red spore per trap. The yield could be increased up to $\sim$45~\% when using lower trap density (from 5,000 traps/mm$^{2}$ to 100 traps/mm$^{2}$), but doing so would reduce the total number of correct pairs per sample (from 1,500~pairs/mm$^{2}$ to 45~pairs/mm$^{2}$) against the requirement of scalability. Although these yields are significantly lower than previously reported values for synthetic particles or bacteria cells~\cite{ni_programmable_2016,ni_capillary_2018, van_kesteren_dna-based_2024, boggon_single-cell_2023}, they are compensated by the large number of traps, resulting in many more correct spore pairs than with micromanipulation. 

Moreover, yeast spore viability---i.e. the proportion of spores physiologically viable that are able to germinate and divide or mate ---can vary drastically (from 0~\% to 100~\%) depending on the strain~\cite{johnston_genotypic_2000,cubillos_assessing_2011,eberlein_hybridization_2019}, sporulation conditions~\cite{taxis_spore_2005} and spore post-processing. Thus, successful cross-hybridization requires both spores within a correct pair to be viable (Figure 1C). Assuming that the spore viabilities of the two strains are independent, the viability of a spore pair is equal to the product of the individual spore viabilities of Strain~\#1 and Strain~\#2. Finally, among these correct and viable pairs, only 50\% of them are mating-type compatible ($a \times \alpha$) with the rest being incompatible ($a \times a$ or $\alpha \times \alpha$; Figure 1C). Again, even with low sCAPA yields and low spore viability, the large number of traps still enables obtaining a significant number of hybrids.

\begin{figure}[h]
\centering
\includegraphics[width=1\textwidth]{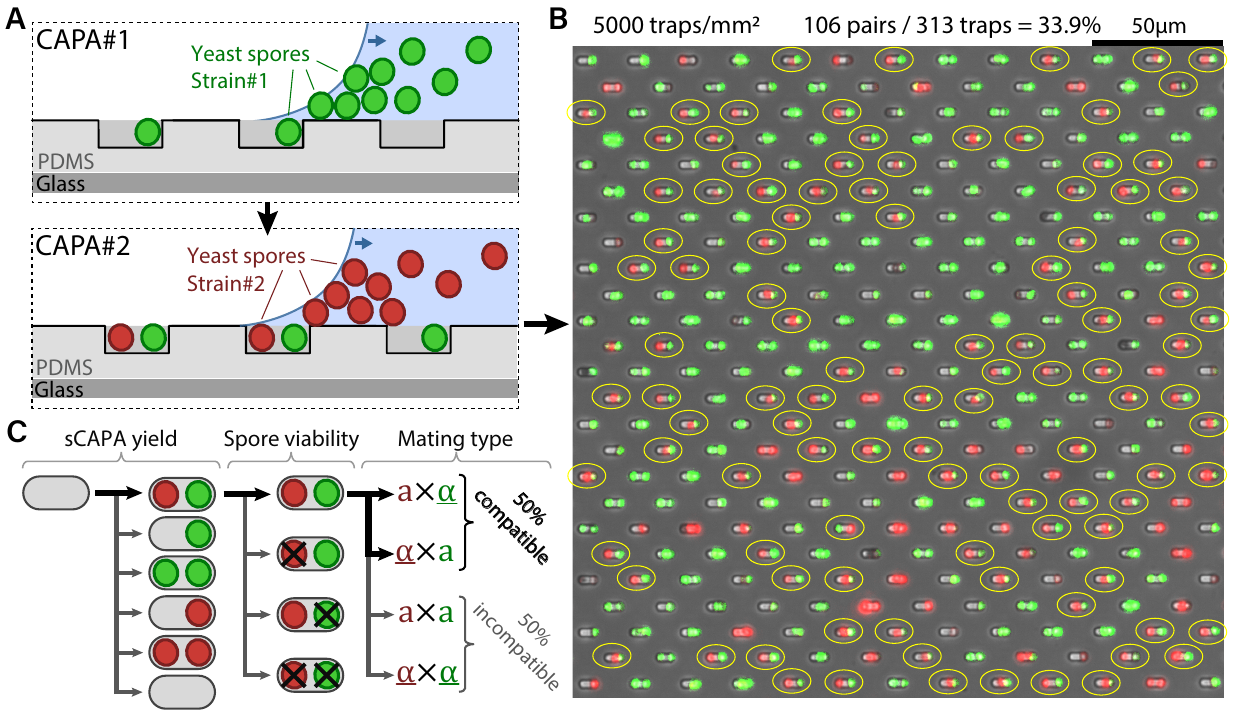}
\caption{\textbf{Sequential capillary assembly (sCAPA) and pairing of yeast spores.} (A) Schematic illustration of the two-step sequential capillary assembly (sCAPA) process. Spores of Strain~\#1 (green) are patterned into traps on a PDMS substrate during the first deposition (CAPA~\#1), followed by deposition of Strain~\#2 spores (red) into the remaining available space within the traps (CAPA~\#2). (B) Representative microscopy image of patterned spore pairs across a high-density trap array ($5000\text{ traps/mm}^2$) with fluorescence and bright-field overlayed. Yellow ellipses highlight traps containing bicolour spore pairs ($33.9\%$ of the traps). (C) Diagram of the possible outcomes for sCAPA assembly yield, spore viability combinations (both spores viable, only one spore viable, both spores non-viable), and mating-type compatibility. By random combination, it is expected to obtain $50\%$ mating type compatible pairs ($a \times \alpha$) while the rest are incompatible ($a \times a$ or $\alpha \times \alpha$).
}\label{fig_SporePatterning}
\end{figure}

\subsection{\textit{In situ} germination and mating}\label{subsec2.2}

To evaluate the potential of our workflow for yeast hybridization, we monitored the germination and the subsequent mating events of the patterned spores by time-lapse microscopy. We poured melted nutritive agar (1~\% w/v) on the obtained spore-pair arrays to trigger spore germination, mating and growth \textit{in situ} (Figure 2A and Supplementary movie 2), maintaining the array configuration to ease imaging and analysis of the microcolonies (Figure 2B-C). To simplify the interpretations, we first used strains that are not capable of mating-type switching. We used two strains (LI296 and LI297) which possess a plasmid producing a Green or a Red Fluorescent Protein to visualise the fusion and mixing of the cell cytoplasms during the mating event (co-localisation of green and red fluorescence represented in yellow, Figure 2D). Importantly, such fluorescent-protein-producing strains also generate fluorescent spores, allowing to quantify sCAPA yields. We also measured the spore viability by tracking which spore led to cell division or successful mating. The results are summarised in Figure 2E. 
We evaluated the sCAPA yields across $n=2$ independent arrays, with 943 of the 2,058 traps containing correct spore pairs (Array 1: 47.4~\%, Array 2: 44.2~\%). Among these correct pairs, 21\%  (Array 1: 18.0~\%, Array 2: 24.4~\%) had both spores viable---i.e. both exhibiting cell division or leading to successful cross-mating---which corresponds to 46\% in individual spore viability. From these 199 viable pairs, we observed 95 mating events (Array 1: 47.7~\%, Array 2: 47.7~\% of correct and viable pairs) with cytoplasm mixing within the first 3~h after germination. Mating is almost always observed directly after germination without any mitotic division (Figure 2D), although in rare cases one spore can first divide asexually if its partner is slow to germinate (see supplementary movie 3 lower right quadrant). Considering that only 50\% of the viable pairs are mating type compatible, successful cross-hybridization was obtained for 96\% of the viable and compatible pairs. The fact that mating is observed directly after germination indicates that this method should also favour cross-hybridization for homothallic strains because they would not have time to undergo mitosis, mating-type switching and self-mating. This result exemplifies that by controlling the initial configuration with high precision, our spore patterning and pairing technique allows obtaining large quantities of single-cell microscopy data. In addition, the high hybridization success rate observed demonstrates the potential of such pair-making strategy to accelerate yeast breeding.

\begin{figure}[h]
\centering
\includegraphics[width=1\textwidth]{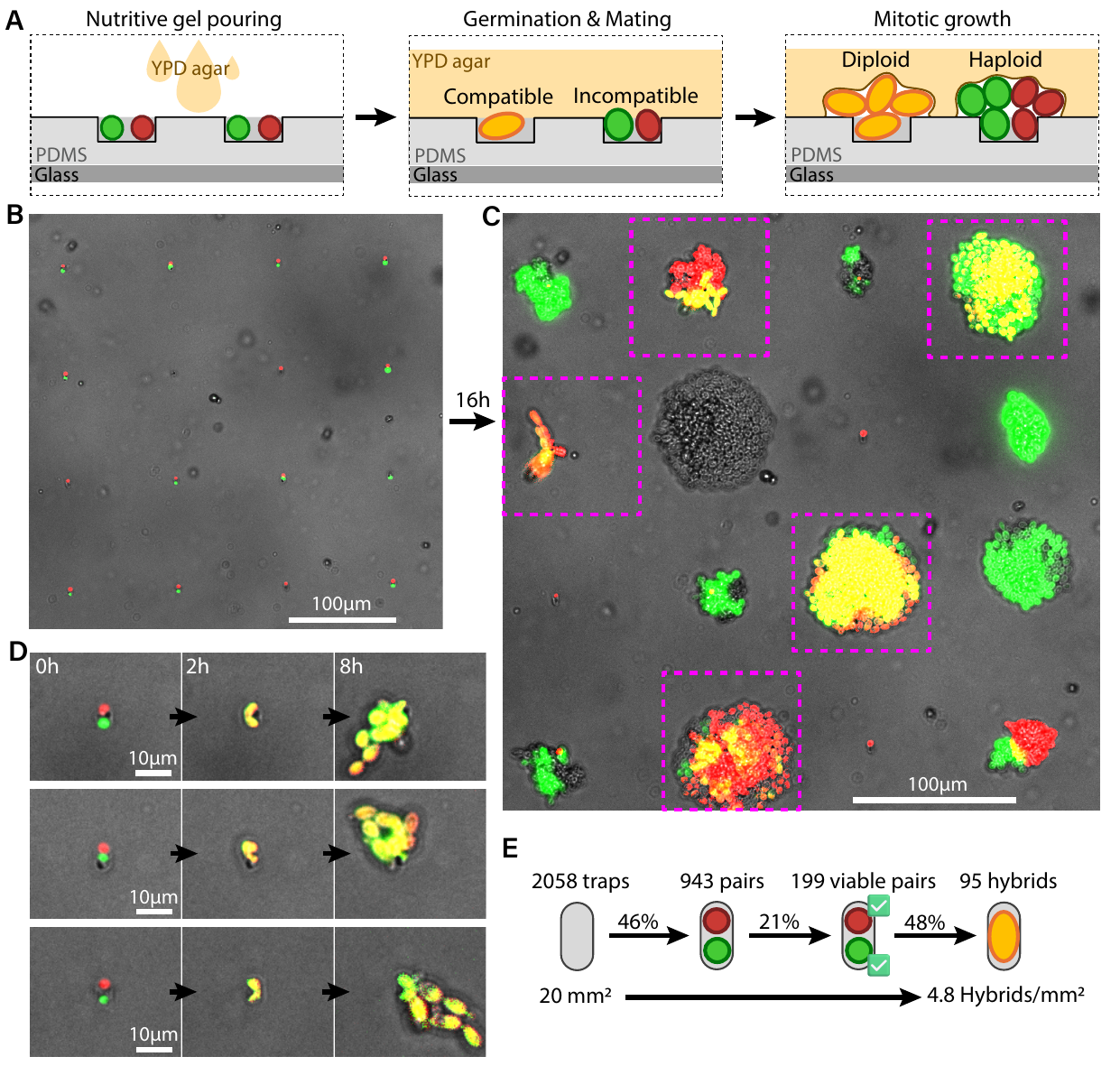}
\caption{\textbf{\textit{In situ} germination, cross-mating, and hybrid colony development} (A) Schematic of the \textit{in situ} growth assay. Nutritive YPD agar (1~\% w/v) is poured directly onto the spore-loaded PDMS template. Compatible spore pairs germinate, mate, and form diploid hybrid colonies, whereas incompatible or single spores develop into haploid colonies. (B) Representative microscopy image of the patterned spore array immediately following YPD agar embedding ($t = 0\text{ h}$) with fluorescence and bright-field overlaid. (C) Image of the same array area after $16\text{ h}$ of incubation. Magenta dashed boxes indicate diploid hybrid microcolonies displaying co-localised green and red fluorescence (yellow signal) due to cytoplasmic mixing during cell fusion. (D) Representative time-lapse microscopy series ($0\text{ h}$, $2\text{ h}$, and $8\text{ h}$) capturing individual spore pair germination, cell fusion, and clonal mitotic expansion into a dual-fluorescent diploid colony. (E) Quantification of the pipeline efficiency for hybridization across a $20\text{ mm}^2$ template ($2058\text{ traps}$). sCAPA yielded $943\text{ correct pairs}$ ($46\%$ assembly yield), of which $199\text{ pairs}$ were viable ($21\%$ pair viability). Cytoplasmic mixing confirmed the generation of $95\text{ hybrids}$ ($48\%$ of viable pairs, corresponding to $\sim96\%$ of compatible pairs), yielding a net output of $4.8\text{ hybrids/mm}^2$.
}\label{fig_InSituMating}
\end{figure}

\subsection{Pair isolation and \textit{ex situ} mating}\label{subsec2.3}

Generating hybrids for industrial application often requires using non-genetically modified organisms to meet regulatory constraints, in particular for the food and beverage industry. In this case, using heterologous plasmids to produce fluorescent proteins is not possible. Yet, verifying that the spore pairs are correct, i.e. composed of one spore of each parent, is very useful to reduce the number of hybrids to screen. We thus developed a fluorescent surface-staining approach for yeast spores based on Atto dyes, whose NHS esters react covalently with exposed primary amine groups on the outer spore wall. This staining is resistant to multiple wash cycles and enables spore labelling across a wide range of fluorescent colours. We stained one parent strain with the green dye Atto 488 and the other one with the red dye Atto 565 (Figure 3A and 3B). In addition, many industrial strains have mating-type switching ability; we therefore used an $HO^+$ strain (i.e. capable of mating-type switching by endonuclease gene conversion) in the subsequent experiment to demonstrate the applicability of this technique for homothallic strains (Figure 3B, LI384). To ease the screening step, we chose the second parental strain to be heterothallic ($ho^-$, incapable of mating-type switching, Figure 3B), incapable of synthesising the vital amino-acid uracil (auxotrophy $ura3^-$, Figure 3B, green spores) and used the corresponding selective media lacking uracil (SC-ura). Thus, spores from this strain can only grow in SC-ura if they successfully mated with the other strain that can produce uracil (prototroph $URA3^+$, Figure 3B, red spores). Altogether, the outcome of a viable and mating-type compatible pair isolated in SC-ura is either an outbred via cross-mating or a haplo-selfed diploid via self-mating of the homothallic strain (Figure 3C). Non-compatible mating-type pairs can only lead to the latter case.

Importantly, hybridization generates random genetic reconfigurations that can result in variable strain performance. Isolating clonal lines is therefore required to screen and identify hybrids with optimal genetic recombination for a target application. Instead of isolating the obtained hybrids after mating, we explored the potential of isolating spore pairs prior to their germination. To achieve this in a high-throughput manner, we used a sorting cytometer to isolate single spore pairs in well plates. 

To use cytometry sorting,  the sCAPA spore aggregates must first be released from the PDMS template. For this we used an ice droplet transfer method previously reported for synthetic colloids~\cite{ni_programmable_2016,van_kesteren_dna-based_2024}: a water droplet covering the trap array is frozen, plucked abruptly and thawed in water in an Eppendorf tube (Figure 3D). Virtually all spores are removed from the PDMS template, but whether the ice droplet transfer impacts the spore clusters---by breaking or aggregating them---is difficult to estimate. Nevertheless, the obtained suspension of spore clusters contains a significant number of correct bicolour pairs, mixed with single spores, mono-colour spore pairs and larger spore aggregates (Figure 3E). The spore cluster dispersion is then purified using fluorescence-activated cell-sorting (FACS) to only select for correct pairs exhibiting bicolour fluorescence (magenta rectangle in Figure 3F). We verified that the selected gating was appropriately sorting correct pairs using the imaging capability of our instrument (Figure 3G), although this functionality is not mandatory for the sorting process and the success of the method. The sorted pairs are collected in a 96-well plate as single pairs per well (Figure 3H). To trigger germination and mating, 200~µL of nutritive liquid media is then added in each well. Among the 96 correct pairs, 19 resulted in visible growth, which agrees with the $\sim$20~\% pair viability measured in Figure 2. We then screened the obtained isolated strains by PCR targeting LI277's specific sequence, indicating successful cross-hybridization when positive. Among the 19 strains, 9 were successfully cross-hybridized outbreds (Figure S3), corresponding to the expected 50~\% chance to form mating-type compatible pairs. This indicates that the sorted pairs remain in contact during the sorting process despite the cytometry shear flow, and demonstrate that combining FACS with sCAPA has great potential for high-throughput yeast strain breeding.

\begin{figure}[h]
\centering
\includegraphics[width=1\textwidth]{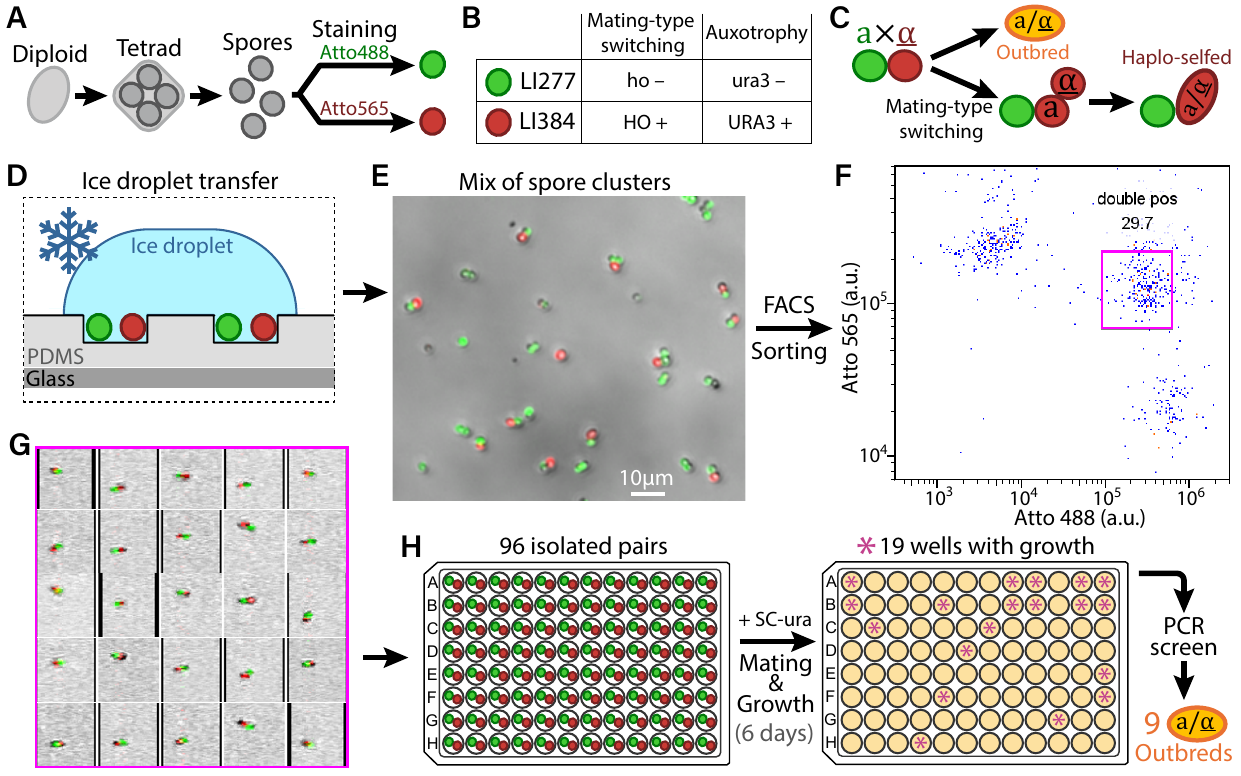}

\caption{\textbf{Spore staining and FACS sorting for \textit{ex situ} hybridization.} (A) Schematic of yeast spore staining via covalent binding of the fluorescent dyes Atto 488 (green) and Atto 565 (red) NHS esters to the outer spore wall proteins post-tetrad digestion. (B) Table summarising the genotypes of parent strains. The spores labelled in green (strain LI277) do not possess mating-type switching capacity ($ho^-$) and require uracil supplement to grow (auxotroph $ura3^-$), the red ones (strain LI384) can switch their mating type ($HO^+$) and synthesise their own uracil (prototroph $URA3^+$). (C) Expected mating outcomes in selective media: cross-mating of compatible $a \times \alpha$ spores produces prototrophic outbred hybrids ($a/\alpha$), whereas self-mating of homothallic $HO^+$ spores generates haplo-selfed diploids. (D) Schematic of the ice droplet transfer method. A water droplet frozen over the PDMS trap array is abruptly detached to release trapped spore clusters into liquid suspension. (E) Microscopy image of the retrieved spore cluster suspension containing single spores, bicolour pairs, monocolour pairs, and larger aggregates, with fluorescence and bright-field overlaid. (F) Flow cytometry (FACS) bivariate scatter plot (Atto 565 vs. Atto 488 intensity) used to define the double-positive sorting gate (magenta rectangle, $29.7\%$ gate frequency) for bicolour spore pairs. (G) Flow cytometry imaging stream confirming single bicolour spore pair events within the double-positive selection gate. (H) High-throughput single pair sorting into 96-well plates. After addition of SC-ura liquid media, visible growth was observed in 19 wells after 6 days of incubation. PCR screening confirmed 9 outbred hybrids, matching the expected $50\%$ mating-type compatibility. }\label{fig_Sorting}
\end{figure}

\section{Discussion}\label{sec3}

In this study, we demonstrated a micro-patterning platform that overcomes a major throughput bottleneck in classical yeast breeding. By combining sequential capillarity-assisted particle assembly (sCAPA), covalent spore-surface staining, and single-pair FACS sorting, we established a scalable pipeline for generating and isolating outbred yeast hybrids from homothallic parental lines without genetic modification.
The main advantage of sCAPA lies in its ability to enforce spatial proximity between two foreign spores with high-throughput. In classical mass-mating protocols, homothallic ($HO^+$) yeast strains self-fertilise rapidly because individual spores undergo mating-type switching during early mitotic divisions, leading to haplo-selfing (or auto-diploidisation) before outcrossing with foreign spores can occur. Our time-lapse imaging confirms that positioning compatible spores in close physical proximity within micro-metric traps promotes immediate cell fusion upon germination (within $\sim$3~h), yielding a 96~\% hybridization success rate among viable compatible pairs prior to any mitotic division. Combined with the results obtained when sorting and isolating spore pairs of a homotallic strain, this indicates that cross-hybridization happens before any $HO$-mediated mating-type gene conversion. The main advantage of promoting direct mating after germination is to obtain pure clonal microcolonies of outbred hybrids which do not require reisolating the hybrids from haploid or self-mated diploid cells.
Compared to the slow conventional spore micromanipulation, sCAPA generates thousands of spatially ordered spore pairs per square millimetre in a two-step deposition process that takes approximately one hour with minimal manual intervention. This method can also be scaled-up by running multiple depositions in parallel over a large number of trap arrays. Furthermore, the Atto-dye NHS ester spore wall staining method we developed provides the possibility to perform dual fluorescence-based sorting, while maintaining strict non-GMO compliance required for industrial food and beverage applications. Compared to the previously reported chitosan stain Eosin Y which has the advantage of selectively labelling spore against vegetative cells~\cite{baker_chitosan_2007, hoffmann_long-chain_2017}, our method enables a multicolour fluorescence staining approach. Dual-fluorescence sorting to produce non-GMO yeast hybrids was first demonstrated using vegetative cells of heterothallic strains~\cite{bell_flow_1998}, and was later extended to homothallic strains by staining freshly germinated spores followed by bulk liquid mass-mating and post-mating sorting of fused cells~\cite{gorter_de_vries_phenotype-independent_2019}. For homothallic strains, however, this bulk liquid strategy requires carefully optimising the timing of post-germination staining to limit haplo-selfing, and suffers from high false-positive sorting rates due to dye transfer between cells without actual hybridization, significantly restricting the outcrossing throughput.
Currently, the overall efficiency of our pipeline is primarily limited by spore viability. Future iterations of this platform could integrate a live/dead fluorescent stain (such as Sytox blue or Propidium iodide) into the FACS gating scheme that would enable selective sorting of exclusively viable spore pairs, maximizing the number of outbred hybrids per well-plate.
The method could also be improved by further optimising sCAPA deposition yields and increasing spore viability although this can always be compensated by increasing the number of sCAPA depositions template to be sorted.
Providing that one can obtain enough spores from the parental strain to hybridize to achieve the spore concentration required for CAPA deposition ($\sim$1 × 10$^{7}$~CFU/mL, 40~µL per deposition), this hybridization method could be used for any \textit{Saccharomyces cerevisiae} strains and possibly even for other yeast taxa (\textit{Schizosaccharomyces}, \textit{Komagataella} and \textit{Kluyveromyces}).
Altogether, capillary-assisted particle assembly is a promising technic to manipulate fungal spores with high precision and statistics, for both fundamental and applied research.

\section{Methods}\label{sec4}

\subsection{Strains and plasmids}\label{subsec4.1}
Experiments were conducted using diploid \textit{Saccharomyces cerevisiae} strains from the SK1 cell line. The list of strains can be found in the supplementary materials (supplementary Table S1). The strains constitutively producing fluorescent proteins were made by classic lithium acetate transformation of an expression plasmid following a published protocol~\cite{daniel_gietz_transformation_2002}. The pMLB010 plasmid was constructed via classic Gibson Assembly, amplifying the yEGFP sequence from pILGFP92 by PCR and seamlessly cloning it into the pYTK216 plasmid linearised with BgLII and BamHI restriction enzymes, replacing the mRuby2 coding sequence. The list of plasmids and primers can be found in the supplementary materials (supplementary Table S2 \& S3).

\subsection{Sporulation and spore suspension preparation}\label{subsec4.2}
Spores were prepared using potassium acetate sporulation medium agar following a published protocol~\cite{elrod_optimizing_2009}. Cells from frozen stocks were spread over a YPD agar plate and grown for 24h at 30~°C. The surface of the YPD agar was scraped with an inoculation loop to transfer the diploid cells over the sporulation agar plate composed of KAc 1\%, 0.8~g/L CSM drop out (Formedium) and 2\% agar. After 6 days at 30~°C, asci containing spores were harvested with 500~µL of 0.1\% Tween-20, washed 2× with 1~mL of 0.1\% Tween-20 by centrifugation (300~g, 1~min). The asci were then digested with Zymolyase (Zymo Research) at 10~U/mL for 1~h at 37~°C and 225~rpm, and washed 3× with 1~mL of 0.1\% Tween-20 by centrifugation (300~g, 1~min). To ensure spore release from their ascus and vegetative cell lysis, the suspension was sonicated for 5~min with an immersion sonication probe (Branson Ultrasonics Sonifier 250) at power 1 with a 20\% duty cycle on ice, and washed 3× with 1~mL of 0.1\% Tween-20 by centrifugation (300~g, 1~min). Spore purity (absence of vegetative cells and cell debris) was checked by microscopy. When the observed spore purity was lower than 95\%, we performed an additional step of Zymolyase digestion for 30~min followed by 2 minutes of sonication. Spore suspensions were kept in 0.1\% Tween-20 at 4~°C for up to a month. To stain the surface of non-fluorescent spores with a fluorescent dye, we first washed the spore 2× with 1~mL of 0.1~M sodium bicarbonate buffer by centrifugation (300~g, 1~min), sonicated them on ice for 1~min to resuspend them, added 10~µL of either Atto 488 NHS ester for green fluorescence or Atto 565 NHS ester for red fluorescence (Sigma-Aldrich) per mL of spore suspension, incubated for 1~h at 30~°C at 220~rpm in the dark. The dye stocks were made in DMSO at 2~mg/mL corresponding to a final concentration of 20~µg/mL for the staining.

\subsection{Microfabrication of the trap arrays in PDMS}\label{subsec4.3}

The PDMS templates for spore deposition were produced by replica moulding. The master moulds were fabricated by two-photon lithography on 2.5 × 2.5 cm fused silica substrates using a Nanoscribe Photonic Professional GT2 (Nanoscribe GmbH). The photoresist IP-Dip and a 63 × NA 1.4 objective were used with default printing parameters. The printed master moulds were immersed into PGMEA for 20~min and rinsed with isopropyl alcohol to wash the unpolymerised photoresist. The master moulds were then placed in a 365 nm UV oven for 10~min to ensure full curing. The master moulds were fluorosilanised by chemical vapor deposition of fluoro-octyl-trichloro-silane for 1~h under vacuum and subsequently rinsed with ethanol and baked at 110~°C for 10~min before replica moulding.
The dimension of a printed cuboid trap is 7.5 × 3.5 × 2.3~µm (l × w × h). The dimensions of printed trap arrays were 2 × 4 mm. The high density array used for \textit{ex situ} mating follows a diagonal square lattice with a diagonal trap spacing of 20~µm. The low density array used for \textit{in situ} mating follows a square lattice with a trap spacing of 100~µm.
PDMS templates were fabricated using a PDMS precursor and curing agent in 10:1 weight ratio. Mixtures were poured onto the master moulds and degassed for 30~min. The PDMS templates were polymerised overnight in an oven at 70~°C and were detached from the master moulds to carry out spore deposition.

\subsection{Spore deposition}\label{subsec4.4}

The assembly was carried out using the setup and protocol previously described~\cite{malaquin_controlled_2007}. The PDMS templates were placed on a motorised translation stage. 40~µL of spore suspension was pipetted between the moving substrate and a fixed PDMS slide above the substrate at a distance of approximately 1~mm. The substrate was moved at 4~µm/s, taking approximately 30~min per deposition. The spore suspensions used for deposition were prepared as follows: 200~µL of spore solution was centrifuged (1~min at 300 g) and resuspended in 200~µL of 0.1~\% v/v Tween-20 50~mM Tris buffer and sonicated on ice for 2~min. The Tris buffer was not pH balanced to favour high pH which prevents spore aggregation. The concentration of spore suspension used for deposition was $\sim$1 × 10$^{7}$~CFU/mL.

\subsection{Growth conditions}\label{subsec4.5}
The loaded template was placed into a Nunc™ glass bottom dish (4~cm in diameter). Yeast extract Peptone Dextrose (YPD) with 1~\% w/v agar was melted in a microwave and allowed to equilibrate in a 60°C water bath. Using a serological pipette, 3~mL of the melted YPD agar was poured onto the spore-loaded PDMS template and allowed to cure for 5~min lid open inside a biosafety cabinet. SC-ura liquid media is composed of 6.7~g Yeast Nitrogen Base without amino acids (Sigma-Aldrich), 0.8~g Complete Supplement Mixture drop-out -URA (Formedium) and 20~g glucose in 1~L.

\subsection{Microscopy imaging}\label{subsec4.6}
Bright-field and fluorescence images were captured every 20~minutes using an inverted Nikon Eclipse Ti2-E epifluorescent microscope, equipped with a Nikon objective 20x/0.45 S Plan Fluor ELWD, an Orca-flash4.0 Hamamatsu camera, a Lumencor SPECTRA Light Engine, a Perfect focus system (PFS) and a controlled temperature box set at 30~°C. 
Fluorescence images were acquired with the filter cube GFP-4050B (EX466/40-495-EM525/50), the 470~nm LED at 50~\% power and exposure time 500~ms for green fluorescence, and with the filter cube TxRed-4040C (EX562/40-593-EM624/40), the 555~nm LED at 50~\% power and 500~ms exposure time for red fluorescence. 

\subsection{Spore pair viability and mating frequency quantification}\label{subsec4.7}
Spore pair viability was measured by manually counting the number of correct pairs (one green and one red spore) and the number of viable pairs among the counted correct pairs (i.e. which result in either cell growth with both green and red fluorescence or successful mating evidenced by cytoplasm mixing). The mating frequency was measured by manually counting the number of successful mating evidenced by cytoplasm mixing among the viable and correct pairs. Care was taken to distinguish true cytoplasmic mixing from false-positive yellow signals arising from the vertical superposition (along the $z$-axis) of distinct green and red cells by tracking fluorescence dynamics across the time-resolved data. Because cells were grown on non-selective YPD agar, stochastic plasmid loss occurred after multiple mitotic divisions ($>$8~h), causing confirmed hybrid microcolonies to appear only partially yellow at later time points.

\subsection{Spore assembly recovery and sorting}\label{subsec4.8}
Harvesting of spore clusters was carried out following a protocol previously described for synthetic colloids~\cite{ni_programmable_2016,van_kesteren_dna-based_2024}. The spore-loaded PDMS template was placed on a copper block at -50~°C, a 10~µL MilliQ water droplet was pipetted on the spore array while the tip of a blunt needle was placed in the liquid. The drop was left to freeze for 30~s and was then stripped abruptly from the surface by pulling on the needle, transferred to an Eppendorf tube containing 50~µL MilliQ water and left to thaw at RT for 10~s. Samples were sorted on a BD FACSDiscover S8 spectral cell sorter equipped with 5 lasers (349~nm, 405~nm, 488~nm, 561~nm, and 640~nm) and 78 spectral fluorescence detectors, using a 100~µm nozzle. Doublet discrimination and exclusion of larger clusters were achieved by sequential geometry gating on side scatter (SSC-H vs. SSC-W) and light loss extinction parameters (LightLoss-H vs. LightLoss-W) prior to selecting double-positive fluorescent spore pairs. Correct pairs were gated based on green and red fluorescence signal and sorted as single pair per well in a 96-well plate (TPP) containing 100~µL MilliQ water per well. After adding 200~µL of SC-ura liquid media in each well, the 96-well plate was incubated at 30~°C without agitation for 6~days. Wells exhibiting growth can be seen by the naked eye as $\sim$2~mm sized microcolonies.

\subsection{Hybrids PCR screening}\label{subsec4.9}
Wells with growth in SC-ura were streaked on YPD plates to perform colony PCR. The PCR reaction targeted the HisG sequence (expected product size $\sim$500~bp), only present in the green stained strain (LI277) genome, which confirm a cross-hybridization event because this strain cannot grow in SC-ura. The list of primers can be found in the supplementary materials (supplementary Table S3). The cell lysis was performed in water at 99~°C following a published protocol~\cite{chu_yeast_2017}. PCR reaction were performed using 10~µL DreamTaq Green MM2X, 1~µL primer oMLB29 and 1~µL primer oMLB30 (10~nmol/ml), 1~µL of the yeast lysate and 7~µL nuclease-free water. A VWR Doppio Gradient Thermal Cycler was used to perform the following steps: initial denaturation step at 95~°C for 3~min, followed by 36 cycles of denaturation at 95~°C for 30~s, annealing at 50~°C for 30~s, and extension at 72~°C for 1~min, and a final extension step was performed at 72~°C for 5~min. Gels were prepared with 1~\% agarose and GelRed stain (Biotium) in TAE buffer. Gel electrophoresis was performed using a E0202-VWR power supply in constant mode at 150~V for 30min. The gel was imaged using a Bucher Biotec gel imager. Gel wells were loaded using 10~µL of PCR product or 10~µL of GeneRuler DNA Ladder Mix (Thermo Scientific).

\section{Data availability}

All the data supporting the findings of this study are included in the article and its Supplementary Information file. Additional data may be requested from the authors.

\section{Code availability}
No custom software or code was developed for this study.

\bibliography{24092026}

\section{Acknowledgements}
We thank Prof. Matthias Peter from ETH Zurich Biology department for giving us the strain LI277.
We thank Pascal Hersen from Physics of Cells and Cancer unit at Institute Curie for giving us the expression plasmid pYTK216.
We thank Victor Guadalupe and Sylvain Pouzet from Lesaffre for their suggestions to improve the industrial relevance of this proof-of-concept.
We thank the Flow Cytometry Core Facility of the ETH Zurich for cell sorting and/or support with flow cytometric analysis. 

\section{Author information}

\subsection{Authors and Affiliations}

\subsection{Contributions}
Conceptualisation: M.L.B.; Data curation and Formal analysis: M.L.B.; Funding acquisition: L.I.; Investigation: M.L.B.; Methodology: M.L.B.; Project administration: E.S., L.I.; Visualisation: M.L.B.; Writing - original draft: M.L.B., E.S., L.I.; Writing - review $\And$ editing: all authors.

\section{Ethics declarations}
The authors declare no competing interests.

\section{Peer review}

\section{Additional information}

\section{Supplementary information}

\section{Rights and permissions}

\end{document}


\title[Article Title]{Supplementary information

Accelerated Yeast Hybridization Platform}

\newgeometry{left=2cm, right=2cm, top=2.5cm, bottom=2.5cm}

\maketitle

\tableofcontents
\newpage

\section{Supplementary tables}\label{sec1}
\figuresection{Table S1: Strain list}
\begin{table}[htbp]
  \centering
  
  \label{tab:strains}
  \begin{tabular}{@{}c@{}}
    \includegraphics[width=\textwidth]{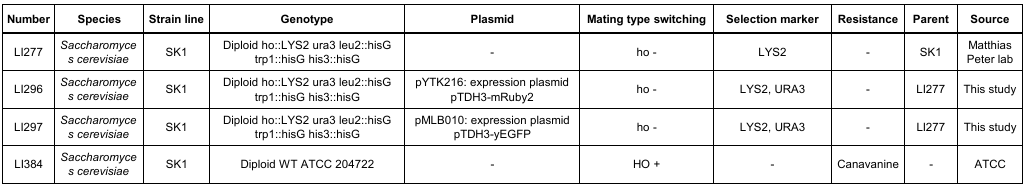}
  \end{tabular}
  \caption{Yeast strains used in this study.}
\end{table}

\figuresection{Table S2: Plasmid list}
\begin{table}[htbp]
  \centering
  
  \label{tab:plasmids}
  \begin{tabular}{@{}c@{}}
    \includegraphics[width=\textwidth]{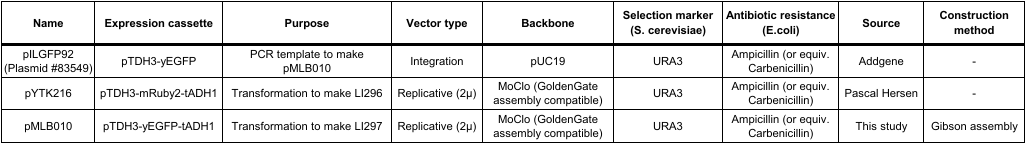}
  \end{tabular}
  \caption{Plasmids used in this study.}
\end{table}

\figuresection{Table S3: Primer list}
\begin{table}[htbp]
  \centering
  
  \label{tab:primers}
  \begin{tabular}{@{}c@{}}
    \includegraphics[width=\textwidth]{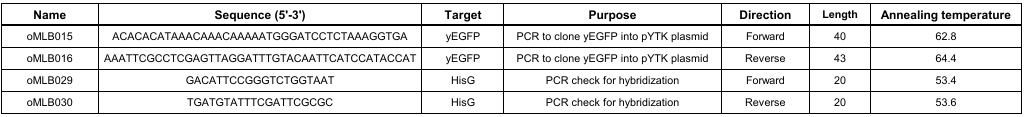}
  \end{tabular}
  \caption{Primers used in this study.}
\end{table}

\section{Supplementary figures}\label{sec2}

\figuresection{Figure S1 - Yeast spore sedimentation.}\label{subsec2.1}

\begin{figure}[H]
\centering
\makebox[\textwidth][c]{
    \includegraphics[width=1\textwidth]{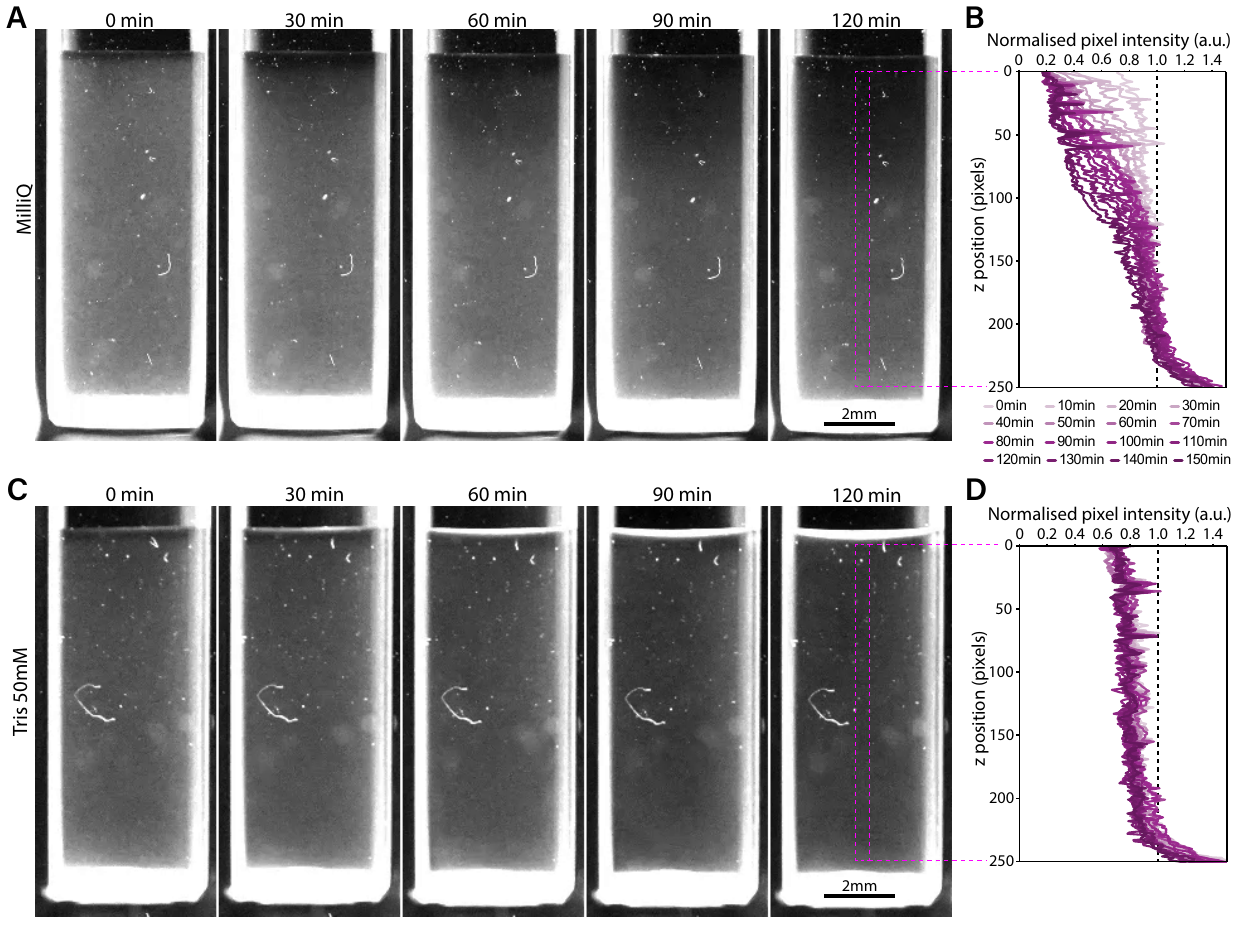}
    }
\caption{(A) Time-series of the sedimentation of a yeast spore suspension in MilliQ water inside a cuvette. (B) Pixel intensity profiles along the z axis measured in the magenta rectangle and its evolution with time. The sedimentation in MilliQ water is evidenced by the reduction of intensity in the upper part of the cuvette with time. (C) Time-series of the sedimentation of a yeast spore suspension in Tris buffer (50mM) inside a cuvette. (D) Pixel intensity profiles along the z axis measured in the magenta rectangle and its evolution with time. The suspension in Tris buffer is stable for at least 2.5~h, evidenced by the homogeneous and stable intensity throughout the cuvette.}\label{figsup_CAPARoof}
\end{figure}

\figuresection{Figure S2 - sCAPA yield across different fields of view and biological replicates.}\label{subsec2.1}

\begin{figure}[H]
\centering
\makebox[\textwidth][c]{
    \includegraphics[width=1\textwidth]{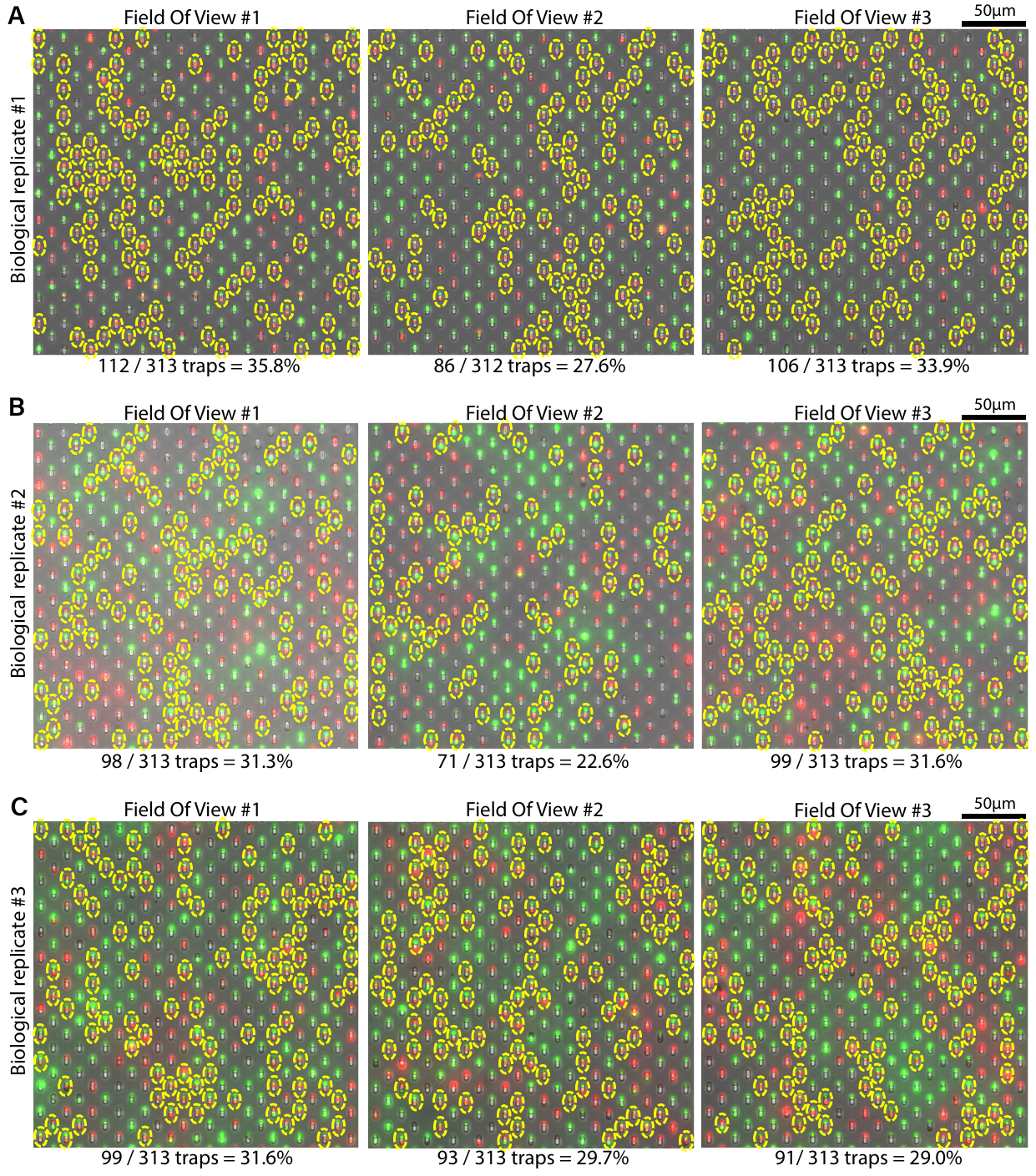}
    }
\caption{(A), (B) and (C) Microscopy images of patterned spore pairs across a high-density trap array ($5000\text{ traps/mm}^2$) with fluorescence and brightfield overlaid for three different biological replicates. Yellow ellipses highlight traps containing bicolour spore pairs. The corresponding sCAPA yield is displayed below each image.}\label{figsup_CAPARoof}
\end{figure}

\figuresection{Figure S3 - PCR screening for cross-hybridization.}\label{subsec2.3}

\begin{figure}[H]
\centering
\makebox[\textwidth][c]{
    \includegraphics[width=1\textwidth]{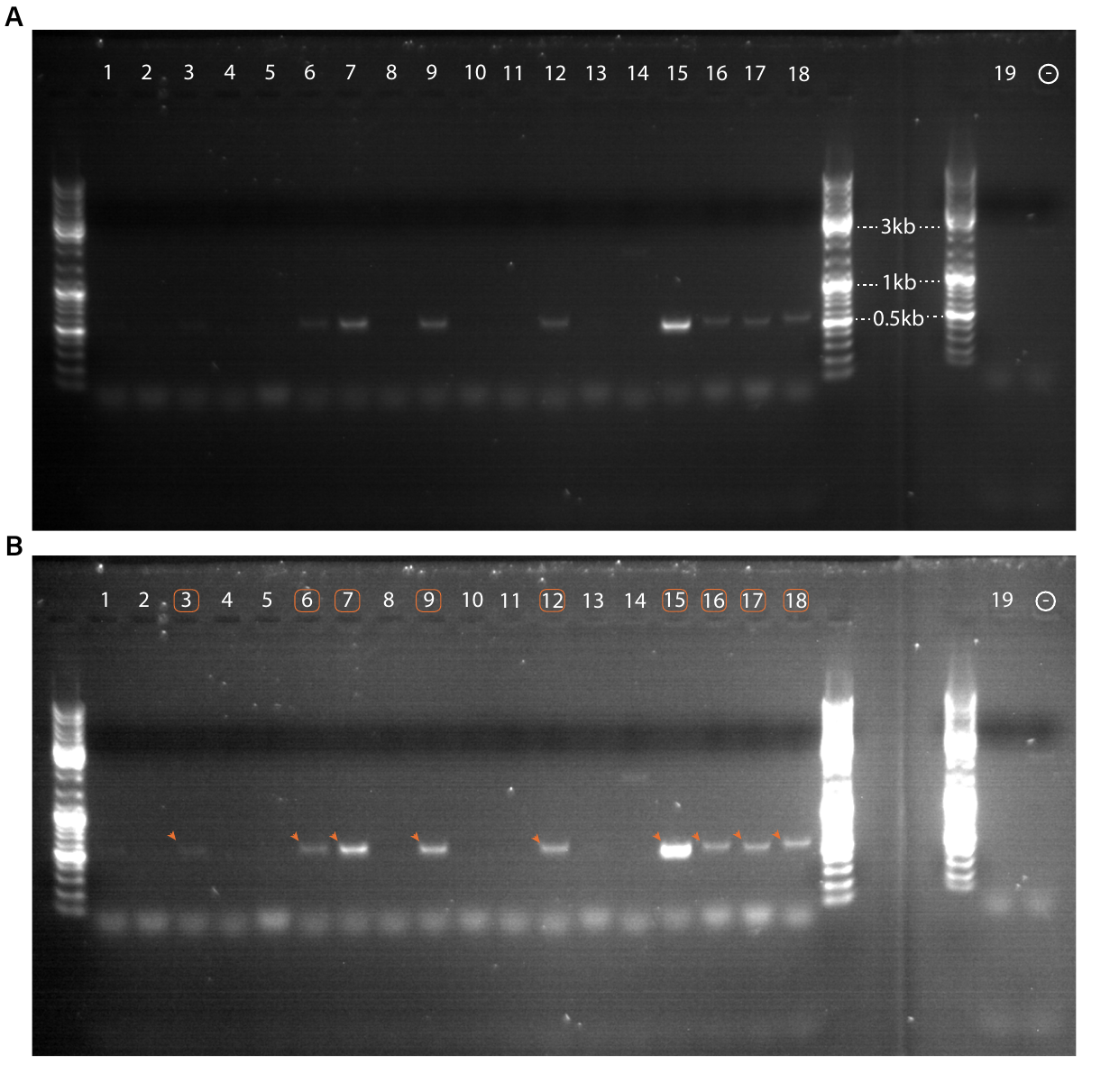}
    }
\caption{(A) Image of the electrophoresis gel loaded with the PCR products targeting the HisG genetic marker sequence (0.5~kb) from the 19 colonies isolated after single-pair FACS sorting and incubation in SC-ura selective media (lanes 1–19). The HisG sequence is specific to the uracil auxotrophic parent strain LI277 (ura3 -), providing genomic confirmation of cross-hybridization (outbred strain formation). DNA ladder molecular weight markers are indicated on the right ($0.5\text{ kb}$, $1\text{ kb}$, and $3\text{ kb}$), and $\ominus$ denotes the no-template negative control.  (B) Contrast enhanced image of (A) with orange arrow indicating positive bands. The 9 positive outbred hybrid isolates are highlighted with orange circles (lanes 3, 6, 7, 9, 12, 15, 16, 17, and 18)}\label{figsup_CAPARoof}
\end{figure}

\newpage
\section{Supplementary information}

\figuresection{Supplementary Movie 1} (AVI, 312 MB): Capillary-assisted particle assembly with yeast spores observed by bright-field microscopy.

\figuresection{Supplementary Movie 2} (AVI, 25 MB): Time-lapse of \textit{in situ} germination, mating and growth of spore pairs confined between the PDMS and the nutritive agar gel. The two strains possess a plasmid producing a Green or a Red Fluorescent Protein to visualise the mixing of the cell cytoplasms during the mating event.

\figuresection{Supplementary Movie 3} (AVI, 63 MB): Close-up view of the time-lapse of \textit{In situ} germination, successful mating and growth of spore pairs. Mating is almost always observed directly after germination without any mitotic division, although in rare cases one spore can first divide asexually if its partner is slow to germinate (lower right quadrant).

\makeatletter
\immediate\write\@auxout{%
  \string\newlabel{dummy-label-for-aux}{{\string\relax}{1}}%
}
\makeatother